\documentclass[11pt,a4paper]{article}
\usepackage[T1]{fontenc}
\usepackage{lmodern,fullpage,microtype}
\usepackage{amsmath,amssymb,amsthm,tikz}
\usetikzlibrary{arrows.meta}
\usepackage{enumitem,float,thm-restate}
\usepackage[hidelinks]{hyperref}
\usepackage[nameinlink,noabbrev]{cleveref}
\newtheorem{theorem}{Theorem}
\newtheorem{lemma}{Lemma}
\crefname{lemma}{Lemma}{Lemmas}
\newtheorem{observation}{Observation}
\crefname{observation}{Observation}{Observations}
\theoremstyle{definition}
\newtheorem{definition}{Definition}
\newcommand{\boxproblem}[4]{\begin{center}\fbox{\begin{minipage}{0.91\linewidth}
\textsc{#1}\par\smallskip
\textbf{Input.} #2\par\textbf{Question.} #4\par\textbf{Parameter.} #3
\end{minipage}}\end{center}}
\newcommand{\NP}{\mathrm{NP}}
\newcommand{\coadv}{\mathrm{coNP}/\mathrm{poly}}
\title{A Polynomial Compression Lower Bound for\\ \textsc{Directed Feedback Vertex Set}}
\author{Tomohiro Koana \and Soh Kumabe}
\date{}
\begin{document}
\maketitle
\begin{abstract}
We show that \textsc{Directed Feedback Vertex Set} parameterized by solution size does not admit a polynomial kernel, unless $\NP\subseteq\coadv$, answering a long-standing open question in kernelization.
\end{abstract}

\section{Introduction}
A \emph{directed feedback vertex set} of a digraph $D$ is a set $S\subseteq V(D)$ such that $D-S$ is acyclic.
\boxproblem{Directed Feedback Vertex Set (DFVS)}{A digraph $D$ and an integer $k\ge 0$.}{$k$.}{Is there a set $S\subseteq V(D)$ of at most $k$ vertices such that $D-S$ is acyclic?}
DFVS is one of Karp's NP-complete problems~\cite{karp}. While its fixed-parameter tractability has been known since 2008~\cite{chen},
whether DFVS admits a polynomial kernel has been one of the most prominent open problems in kernelization, see, e.g.,~\cite{metakernel,chen,fptschool,dfl,flsz,jansen,kratsch,kw,lms,marxdag,mvl,skw}. Recall that a \emph{polynomial kernel} is a polynomial-time algorithm that maps each instance $(D,k)$ to an equivalent instance $(D',k')$ of DFVS whose size is bounded by a polynomial in $k$. On undirected graphs, \textsc{Feedback Vertex Set} has a kernel with $O(k^2)$ vertices and edges~\cite{iwata,thomasse}, and this size is essentially optimal unless $\NP\subseteq\coadv$~\cite{dvm}. For DFVS, polynomial kernels are known only for larger parameters, such as the feedback vertex number of the underlying undirected graph~\cite{berg} or $k$ plus the size of a vertex set whose deletion leaves bounded treewidth~\cite{wannabe}, or for restricted inputs, such as digraphs without long induced cycles~\cite{dirks} and planar digraphs~\cite{sheng}.

We answer this question in the negative.
\begin{restatable}{theorem}{mainlowerbound}\label{th:main}
{\normalfont \textsc{DFVS}} parameterized by the solution size does not admit a polynomial compression unless $\NP\subseteq\coadv$.
\end{restatable}
As is standard for kernelization lower bounds, our result rules out a \emph{polynomial compression}, which is defined like a polynomial kernel except that the output may be an instance of any fixed problem.
The same lower bound holds for \textsc{Directed Feedback Arc Set} via a standard reduction that replaces each vertex $v$ by an arc $v_{\mathrm{in}}\to v_{\mathrm{out}}$ and each arc $u\to v$ by an arc $u_{\mathrm{out}}\to v_{\mathrm{in}}$.
The proof of \Cref{th:main} is a standard OR-cross-composition~\cite{bjk} from \textsc{3-CNF Satisfiability}.

\section{Proof}\label{sec:proof}
We recall the OR-cross-composition framework of Bodlaender, Jansen, and Kratsch~\cite{bjk}. We state it with the trivial polynomial equivalence relation, which suffices here.
\begin{definition}\label{def:cross}
Let $L\subseteq\Sigma^*$ be a language and let $Q\subseteq\Sigma^*\times\mathbb N$ be a parameterized problem. An \emph{OR-cross-composition} of $L$ into $Q$ is an algorithm that, given strings $I_1,\ldots,I_N\in\Sigma^*$, outputs in time polynomial in $\sum_i|I_i|$ an instance $(y,k)$ such that $k$ is bounded by a polynomial in $\max_i|I_i|+\log N$, and $(y,k)\in Q$ if and only if $I_i\in L$ for some $i$.
\end{definition}

\begin{theorem}[\cite{bjk,flsz}]\label{th:cross}
If an NP-hard language admits an OR-cross-composition into a parameterized problem $Q$, then $Q$ does not admit a polynomial compression unless $\NP\subseteq\coadv$.
\end{theorem}

We prove \Cref{th:main} by an OR-cross-composition of 3-SAT into DFVS. Let $\varphi_1,\ldots,\varphi_N$ be the input formulas. We assume that $N=2^h$ and that all formulas are over $x_1,\ldots,x_n$ with exactly $m$ clauses.
We first state the properties of our instance selector, then give the composition, and finally construct the selector.

\paragraph{The instance selector.}
Our instance selector is given by the following lemma: its minimum feedback vertex sets select which of its leaves remain reachable from its root.
\begin{restatable}{lemma}{selectorlemma}\label{lem:selector}
For every integer $h\ge 0$, one can construct in $2^{O(h)}$ time a digraph $H$ with a root $r$ and leaves $w_1,\ldots,w_{2^h}$ with the following properties.
\begin{enumerate}[label=(\roman*)]
\item\label{sel:min} The minimum size of a feedback vertex set of $H$ is $4h$.
\item\label{sel:some} For every feedback vertex set $X$ of size $4h$, at least one leaf is reachable from $r$ in $H-X$.
\item\label{sel:unique} For every leaf $w$, there is a feedback vertex set $X_w$ of size $4h$ such that $w$ is the unique leaf reachable from $r$ in $H-X_w$.
\end{enumerate}
\end{restatable}

\paragraph{The composition.}
Take the instance selector $H$ of \Cref{lem:selector}; its leaf $w_i$ will represent $\varphi_i$.
For each $1\le j\le m$, add a set $Q_j:=\{q_{j,x_t},q_{j,\neg x_t}:1\le t\le n\}$ of literal vertices.
Add arcs in both directions between any two distinct vertices of $Q_j$, and between $q_{j,x_t}$ and $q_{j',\neg x_t}$ for all $t$ and $j\ne j'$.
Thus, after deleting a feedback vertex set, at most one vertex of each $Q_j$ remains, and the remaining literals never include both $x_t$ and $\neg x_t$.
Finally, add $q_{j,\ell}\to r$ for every literal vertex, and add $w_i\to q_{j,\ell}$ exactly when $\ell$ does not occur in the $j$th clause of $\varphi_i$. Let $G$ be the resulting digraph and $K:=4h+m(2n-1)$.

\begin{lemma}\label{lem:compose}
The digraph $G$ has a feedback vertex set of size at most $K$ if and only if at least one input formula is satisfiable.
\end{lemma}
\begin{proof}
Suppose that $\varphi_i$ is satisfiable, and pick from each clause $j$ a literal $\ell_j$ that is true under a satisfying assignment. Let $X$ consist of the set $X_{w_i}$ of \Cref{lem:selector}\ref{sel:unique} and all vertices of each $Q_j$ except $q_{j,\ell_j}$, so $|X|=K$. The chosen literals are true under one assignment, so they never include both $x_t$ and $\neg x_t$, and the remaining literal vertices are pairwise non-adjacent. Hence a cycle in $G-X$ through a literal vertex would continue to $r$ and enter a literal vertex from a leaf reachable from $r$ in $H-X_{w_i}$. The only such leaf is $w_i$, which has no arc to any $q_{j,\ell_j}$. Since $H-X_{w_i}$ is acyclic, $X$ is a feedback vertex set of $G$.

Conversely, let $X$ be a feedback vertex set of $G$ with $|X|\le K$. It contains at least $2n-1$ vertices of each $Q_j$ and, by \Cref{lem:selector}\ref{sel:min}, at least $4h$ vertices of $H$. These bounds sum to $K$, so $X$ contains all but one vertex $q_{j,\ell_j}$ of each $Q_j$ and exactly $4h$ vertices of $H$. Since $q_{j,x_t}$ and $q_{j',\neg x_t}$ form a $2$-cycle, the literals $\ell_1,\ldots,\ell_m$ never include both $x_t$ and $\neg x_t$, so some assignment makes all of them true. By \Cref{lem:selector}\ref{sel:some}, some leaf $w_i$ is reachable from $r$ in $H-X$. If $\ell_j$ did not occur in the $j$th clause of $\varphi_i$, then $w_i\to q_{j,\ell_j}\to r$ would close a cycle in $G-X$. Hence the assignment satisfies $\varphi_i$.
\end{proof}

By \Cref{lem:selector}, $(G,K)$ can be constructed in polynomial time, and $K$ is polynomial in $\max_i|\varphi_i|+\log N$. With \Cref{lem:compose}, this is an OR-cross-composition of 3-SAT into DFVS. Since 3-SAT is NP-complete~\cite{karp}, \Cref{th:cross} implies \Cref{th:main}. It remains to construct the instance selector.

\paragraph{Constructing the instance selector.}
Let $T$ be a complete ordered binary tree of height $h$ with root $r$, and let $w_1,\ldots,w_{2^h}$ be its leaves from left to right. The vertex set of $H$ consists of $V(T)$ and, for each depth $0\le d<h$, the vertex set of a digraph $R_d$ defined below. The tree only indexes these vertices; its edges are not arcs of $H$.

\begin{figure}[H]
\centering
\begin{tikzpicture}[>={Stealth[length=2mm,width=1.5mm]},
 vertex/.style={draw,circle,line width=.6pt,inner sep=0pt,minimum size=6.6mm,font=\small,fill=white},
 cyc/.style={->,line width=.6pt,rounded corners=4pt},
 link/.style={->,line width=.5pt,draw=black!40,rounded corners=4pt}]
 \def\gx{2.5}\def\gy{2.1}
 \node[vertex] (a0) at (-\gx,0) {$a_0$};
 \foreach \i in {1,...,4}
   \node[vertex] (a\i) at ({\gx*(\i-1)},0) {$a_{\i}$};
 \foreach \b/\s in {0/1,1/-1}{
   \node[vertex] (z\b) at (-3.9,1.2*\s) {$z^{\b}$};
   \foreach \i in {1,...,4}{
     \node[vertex] (u\b\i) at ({\gx*(\i-1)},\gy*\s) {$u_{\i}^{\b}$};
     \node[vertex] (v\b\i) at ({\gx*(\i-1)+\gx/2},\gy*\s) {$v_{\i}^{\b}$};
   }
 }
 \foreach \b/\s in {0/1,1/-1}{
   \foreach \i/\j in {0/1,1/2,2/3,3/4} \draw[link] (a\i)--(v\b\j);
   \draw[link] (z\b)--(a0);
   \draw[link] (v\b4.east) -- ++(.5,0) |- (-3.9,{(\gy+1.3)*\s}) -- (z\b);
 }
 \foreach \i/\j in {0/1,1/2,2/3,3/4} \draw[cyc] (a\i)--(a\j);
 \draw[cyc] (a4.south) -- ++(0,-.45) -| (a0.south);
 \foreach \b/\s in {0/1,1/-1}{
   \foreach \i in {1,...,4} \draw[cyc] (u\b\i)--(v\b\i);
   \foreach \i/\j in {1/2,2/3,3/4} \draw[cyc] (v\b\i)--(u\b\j);
   \draw[cyc] (v\b4) -- ++(0,.75*\s) -| (u\b1);
 }
 \draw[cyc] (z0) to[bend left=25] (z1);
 \draw[cyc] (z1) to[bend left=25] (z0);
\end{tikzpicture}
\caption{The digraph $R_2$. Black arcs form the four vertex-disjoint cycles, and gray arcs join them.}
\label{fig:selector}
\end{figure}
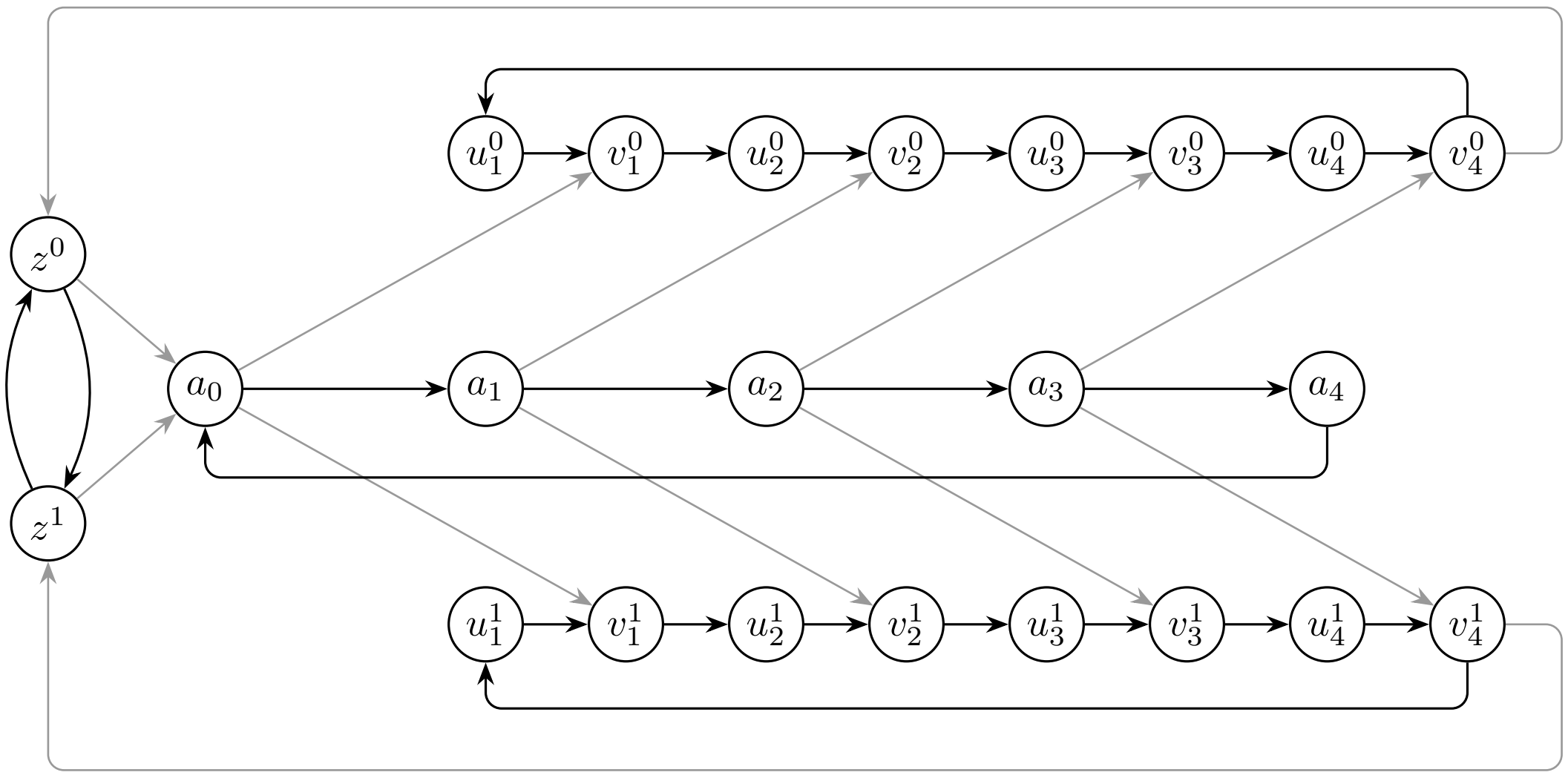

Fix a depth $0\le d<h$. Define the vertex set of $R_d$ by
\[
 V(R_d):=\{a_0,a_1,\ldots,a_{2^d}\}\cup\{z^0,z^1\}
       \cup\{u_i^0,v_i^0,u_i^1,v_i^1:1\le i\le 2^d\}.
\]
The digraphs $R_0,\ldots,R_{h-1}$ are vertex-disjoint. We omit the depth $d$ from the names of their vertices, since it will always be clear from context.
Add the arcs of the following directed cycles:
\[
\begin{aligned}
 &a_0\to a_1\to\cdots\to a_{2^d}\to a_0,\\
 &u_1^0\to v_1^0\to\cdots\to u_{2^d}^0\to v_{2^d}^0\to u_1^0,\\
 &u_1^1\to v_1^1\to\cdots\to u_{2^d}^1\to v_{2^d}^1\to u_1^1,\\
 &z^0\to z^1\to z^0.
\end{aligned}
\]
For each $1\le i\le 2^d$, add the arcs $a_{i-1}\to v_i^0$ and $a_{i-1}\to v_i^1$. Finally, add the paths $v_{2^d}^0\to z^0\to a_0$ and $v_{2^d}^1\to z^1\to a_0$.
\Cref{fig:selector} shows $R_2$.

\begin{figure}[H]
\centering
\begin{tikzpicture}[>={Stealth[length=2mm,width=1.5mm]},line width=.6pt,
 tree/.style={draw,rounded corners=2pt,minimum width=10mm,minimum height=6.6mm,font=\small},
 aux/.style={draw,circle,inner sep=0pt,minimum size=6.6mm,font=\small}]
 \node[tree] (p) at (0,1.25) {$p_i$};
 \node[aux] (u0) at (-2,0) {$u_i^0$};
 \node[aux] (a) at (0,0) {$a_i$};
 \node[aux] (u1) at (2,0) {$u_i^1$};
 \node[tree] (c0) at (-1.25,-1.25) {$c_i^0$};
 \node[tree] (c1) at (1.25,-1.25) {$c_i^1$};
 \foreach \from/\dest in {p/u0,p/a,p/u1,u0/c0,a/c0,a/c1,u1/c1}
   \draw[->] (\from)--(\dest);
\end{tikzpicture}
\caption{The seven arcs joining a parent and its children (rectangles) to vertices of $R_d$ (circles).}
\label{fig:attachments}
\end{figure}
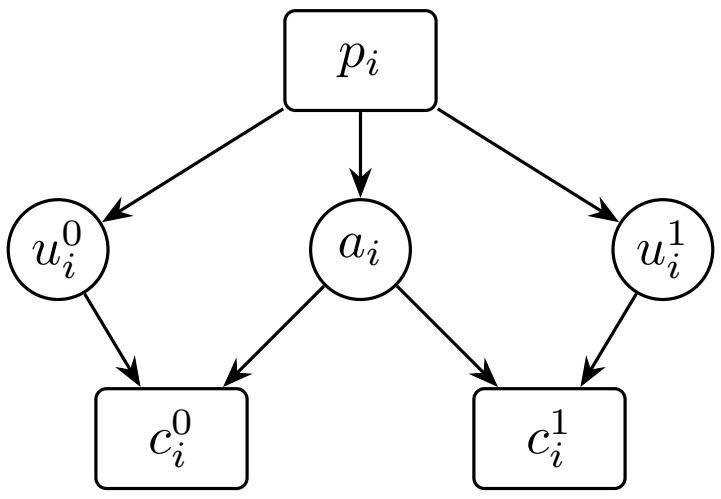

Number the vertices of $T$ at depth $d$ from left to right as $p_1,\ldots,p_{2^d}$. For each $p_i$, let $c_i^0$ and $c_i^1$ be its left and right children, and add the seven arcs $p_i\to a_i$, $p_i\to u_i^0$, $p_i\to u_i^1$, $a_i\to c_i^0$, $u_i^0\to c_i^0$, $a_i\to c_i^1$, and $u_i^1\to c_i^1$, where $a_i$, $u_i^0$, and $u_i^1$ belong to $R_d$ (\Cref{fig:attachments}). Doing this for every depth completes $H$, which has $O(2^h)$ vertices and arcs.

We make two observations about $H$.
\begin{observation}\label{obs:cycles}
The four directed cycles of each $R_d$ give $4h$ vertex-disjoint directed cycles in~$H$. Hence every feedback vertex set of $H$ has size at least $4h$, and every feedback vertex set of size $4h$ contains exactly one vertex of each of these cycles and no vertex of $T$.
\end{observation}
\begin{observation}\label{obs:key}
Let $X$ be a feedback vertex set of $H$ of size $4h$. Then, for every $0\le d<h$ and $1\le i\le 2^d$, the set $X$ does not contain all three of $a_i$, $u_i^0$, and $u_i^1$ of $R_d$.
\end{observation}
\begin{proof}
Otherwise, by \Cref{obs:cycles}, $a_i$, $u_i^0$, and $u_i^1$ are the only vertices of $X$ on their cycles. For the index $b$ with $z^b\notin X$, the digraph $H-X$ then contains the directed cycle
\[
 z^b\to a_0\to\cdots\to a_{i-1}\to v_i^b\to\cdots\to v_{2^d}^b\to z^b,
\]
a contradiction.
\end{proof}

We now prove \Cref{lem:selector}, which we restate for convenience.
\selectorlemma*
\begin{proof}
By \Cref{obs:cycles}, every feedback vertex set of $H$ has size at least $4h$. Together with the sets $X_w$ of size $4h$ constructed for \ref{sel:unique} below, this proves \ref{sel:min}.

For \ref{sel:some}, let $X$ be a feedback vertex set of size $4h$. Then $X\cap V(T)=\varnothing$ by \Cref{obs:cycles}, and by \Cref{obs:key}, every vertex $p_i$ of $T$ at depth $d<h$ has an out-neighbor among $a_i$, $u_i^0$, and $u_i^1$ in $H-X$, and each of these has an arc to a child of $p_i$. Starting at $r$ and repeatedly moving to a child in this way, we reach a leaf in $H-X$.

For \ref{sel:unique}, fix a leaf $w$ of $T$. Define $X_w$ by including, for each edge from $p_i$ to $c_i^b$ on the path from $r$ to $w$ in $T$, the four vertices $a_i,v_i^b,u_i^{1-b},z^{1-b}$ of $R_d$, where $d$ is the depth of $p_i$. The path has $h$ edges, one at each depth, so $|X_w|=4h$. Consider a step from $p_i$ to $c_i^b$ on this path. In $H-X_w$, the only outgoing arc of $p_i$ is $p_i\to u_i^b$, and the only outgoing arc of $u_i^b$ is $u_i^b\to c_i^b$. Following these two arcs at each step shows that $w$ is the unique leaf reachable from $r$ in $H-X_w$.

The remaining task is to show that $H-X_w$ is acyclic. Since contracting each $R_d$ to a single vertex in $H$ yields a DAG, it suffices to give a topological order of each $R_d-X_w$. For the depth $d$ at which the path to $w$ uses $p_i\to c_i^b$, the order is as follows:
\[
\begin{aligned}
 &a_{i+1}\prec\cdots\prec a_{2^d}\prec u_{i+1}^b\prec v_{i+1}^b\prec\cdots\prec u_{2^d}^b\prec v_{2^d}^b\\
 &\prec z^b\prec a_0\prec\cdots\prec a_{i-1}\prec u_1^b\prec v_1^b\prec\cdots\prec u_{i-1}^b\prec v_{i-1}^b\prec u_i^b\\
 &\prec v_i^{1-b}\prec u_{i+1}^{1-b}\prec v_{i+1}^{1-b}\prec\cdots\prec u_{2^d}^{1-b}\prec v_{2^d}^{1-b}\\
 &\prec u_1^{1-b}\prec v_1^{1-b}\prec\cdots\prec u_{i-1}^{1-b}\prec v_{i-1}^{1-b}.
\end{aligned}
\]
Every arc of $R_d-X_w$ points forward in this order, so $X_w$ is a feedback vertex set of $H$.
\end{proof}

\section*{Use of AI}
GPT-6.2 Astra found the original proof of the main theorem and assisted with drafting the manuscript. The authors take full responsibility for the content of this paper.

\end{document}